\documentclass[11pt]{article}
\usepackage[a4paper,margin=28mm]{geometry}
\usepackage[T1]{fontenc}
\usepackage{lmodern,amsmath,amssymb,amsthm,microtype,xcolor}
\usepackage[colorlinks=true,linkcolor=blue!50!black,citecolor=blue!50!black,urlcolor=blue!50!black]{hyperref}
\hypersetup{
  pdftitle={Approximating Text-to-Pattern Hamming Distances via Sparse Colored Convolution},
  pdfauthor={Przemysław Uznański}
}
\newtheorem{theorem}{Theorem}[section]
\newtheorem{lemma}[theorem]{Lemma}
\newcommand{\eps}{\varepsilon}
\newcommand{\softO}{\widetilde O}
\newcommand{\Ham}{\operatorname{Ham}}
\newcommand{\E}{\mathbb E}
\newcommand{\ind}{\mathbf 1}
\title{Approximating Text-to-Pattern Hamming Distances\\
       via Sparse Colored Convolution}
\author{Przemys\l{}aw Uzna\'{n}ski\\[2pt]\small Pathway}
\date{}
\begin{document}
\maketitle

\begin{abstract}
Given a length-\(N\) pattern and a length-\(2N\) text, we approximate
the Hamming distance at every alignment to relative error \(\eps\)
in expected time \(\softO(N+\eps^{-2})\). All estimates are correct
simultaneously with high probability. In particular the running time
is near-linear for every \(\eps\ge N^{-1/2}\).
For two lists of colored positions with sizes \(s_A\le s_B\), we estimate all
equal-color convolution coefficients to additive error \(\delta\) in
expected time \(\softO(N+s_A s_B/\delta^2)\).
\end{abstract}

\section{Introduction and results}\label{sec:model}
For a text \(T\in\Sigma^n\) and pattern \(P\in\Sigma^m\), the
text-to-pattern Hamming distances are
\begin{equation}
 S[i]=\Ham(T[i:i+m],P)
     =\bigl|\{j\in[0,m):T[i+j]\ne P[j]\}\bigr|,
 \qquad 0\le i\le n-m.                                      \label{eq:distances}
\end{equation}
Indices are zero-based and substrings are half-open.
We study the balanced case \(m=N,\ n=2N\), with both strings given
offline. The alphabet consists of polynomially bounded integers.
We use a word RAM with \(\Theta(\log N)\)-bit words, including
preprocessing and output. Here \(\softO\) hides only powers of \(\log N\).

\begin{theorem}\label{thm:all-shifts}
Fix \(C>0\) and \(N^{-C}\le\eps\le1/2\). In expected time
\(\softO(N+\eps^{-2})\) one can compute an array \(S_\eps\) such that,
with probability at least \(1-N^{-10}\),
\[
 S[i]\le S_\eps[i]\le(1+\eps)S[i]\qquad(0\le i\le N).
\]
\end{theorem}

\paragraph{Prior work.}
In 1987, Abrahamson~\cite{abrahamson-1987-generalized-string-matching}
and Kosaraju~\cite{kosaraju-1987-efficient-string-matching} independently
gave algorithms that compute all Hamming distances exactly in
\(O(N^{3/2}\sqrt{\log N})\) time for balanced inputs.
Chan, Jin, Vassilevska Williams and Xu removed the logarithmic factor
with a Las Vegas algorithm taking \(O(N^{3/2})\) expected time
\cite[Thm.~1.2]{chan-jin-williams-xu-2023}.

For relative approximation, Karloff obtained \(\softO(N/\eps^2)\) time
\cite{karloff-1993-approximately-counting-mismatches}.
Kopelowitz and Porat achieved \(\softO(N/\eps)\) in 2015
\cite[Thm.~1]{kopelowitz-porat-2015-breaking-the-variance} and gave a
simpler algorithm with the same bound in 2018
\cite[Thm.~2]{kopelowitz-porat-2018-simple-hamming-approximation}.
Chan, Golan, Kociumaka, Kopelowitz and Porat obtained \(O(N/\eps^2)\)
without logarithmic factors
\cite[Cor.~A.6]{chan-golan-kociumaka-kopelowitz-porat-2020-approximating-hamming}.
Chan, Jin, Vassilevska Williams and Xu gave an
\(\softO(N/\eps^{8/(11-\omega)})\)-time algorithm, where \(\omega\)
is the square matrix multiplication exponent
\cite[Thm.~1.1]{chan-jin-williams-xu-2023}.
Fischer, Kirkpatrick and Nakos obtained \(\softO(N/\eps^{2/3})\) time
\cite[Sec.~1.1]{fischer-kirkpatrick-nakos-2026-sumset-estimation}.
For \(\eps=N^{-a}\) with fixed \(a\ge0\), Uzna\'nski's algorithm runs
in expected time \(\softO(N^{\omega(4a)/2})\)
\cite[Thm.~1.1]{uznanski-2026-approximate-hamming-rectangular}.

\section{From approximate matches to sparse exceptions}\label{sec:reduction}

We start by showing a reduction from computing the distances at a given
set of shifts \(J\), all at distance at most \(h\), to one colored
convolution on \(O(h\log^2 N)\) positions per string.

Direct comparison handles \(N<16\). Otherwise, set
\(Q=\lceil\log_{5/4}(2N)\rceil\) and partition \([0,N+1)\) into intervals
of \(\lceil N/(4Q)\rceil\) consecutive shifts, shortening the last as needed.
For each nonempty
intersection \(G\) of an interval with \(J\), set
\[
 \begin{aligned}
 i_0&=\min G,               & r&=\max G-i_0,\\
 X&=T[i_0:i_0+N+r],         & I&=\{i-i_0:i\in G\}.
 \end{aligned}
\]
There are \(O(Q)\) such groups. Within a group, \(0,r\in I\),
\(r\le N/(4Q)\), and every \(X[s:s+N]\) for \(s\in I\) differs
from \(P\) in at most \(h\) positions.
We first handle a prefix \(P_0=P[0:m]\), \(m\le\lceil N/2\rceil\),
against \(X_0=X[0:m+r]\). The unused suffix of \(X\) gives us room to translate \(X_0\).

\begin{lemma}[Reference windows]\label{lem:reference-windows}
In deterministic \(\softO(N)\) time one can find a nonempty set
\(B\) of nonnegative offsets with \(|(B+s)\setminus B|\le |B|/4\)
for every \(s\in I\). For each \(b\in B\),
\[
 \Ham(X_0,X[b:b+m+r])\le 2Qh,\qquad
 \Ham(P_0,X[b:b+m])\le (2Q+1)h.
\]
\end{lemma}
\begin{proof}
Start with \(B_0=\{0\}\) and compute \(B_{q+1}=B_q+I\) by Boolean
convolution until \(|B_{q+1}|\le 5|B_q|/4\). This happens at some
\(q<Q\), since otherwise \(|B_Q|>(5/4)^Q\ge2N\), whereas
\(B_Q\subseteq[0,Qr]\). All \(O(Q)\) convolutions have length \(O(N)\).
Take \(B=B_q\). Both \(B\) and \(B+s\) lie in \(B_{q+1}\), giving
the overlap bound.

The windows at \(0\) and \(s\in I\) each differ from \(P\) in at
most \(h\) positions. Translating any interval in \([0,N)\) by \(s\)
therefore changes at most \(2h\) symbols. Write \(b\in B\) as a sum
of \(q\) shifts and translate \(X_0\) by them in turn. The windows
stay in \([0,N)\) since \(m+(q+1)r\le\lceil N/2\rceil+Qr\le N\).
Together the steps change at most \(2qh\) symbols. Comparing the first
\(m\) symbols with \(P_0\) adds at most \(h\) more.
\end{proof}

\begin{lemma}[Marking]\label{lem:marking}
In deterministic \(\softO(N)\) time one can mark at most \(8Qh\)
positions in each of \(P_0,X_0\) and assign a reference word \(m_j\)
to each \(0\le j<m+r\). At shift \(s\in I\), we compare \(P_0[j]\)
with \(X_0[j+s]\) for \(0\le j<m\). If the pattern position is unmarked,
then \(P_0[j]=m_j=m_{j+s}\). If the text position is unmarked, then
\(X_0[j+s]=m_{j+s}=m_j\). In particular, if both positions are unmarked,
the two symbols agree.
\end{lemma}
\begin{proof}
Write the symbols in binary. At position \(j\), take the bitwise majority
\(m_j\) of the words \(X[j+b]\), \(b\in B\), breaking ties by zero.
One correlation with \(\ind_B\) per bit counts the ones at every \(j\).
In either string mark a symbol if some bit agrees with at most \(3/4\)
of these words in that bit. Each mark thus differs from at least
\(|B|/4\) whole words. For the integer \(q<Q\) in the proof of
Lemma~\ref{lem:reference-windows}, each offset contributes at most
\((2q+1)h\) disagreements in either string. Summing over \(B\) gives
at most \(4(2q+1)h\le 8Qh\) marks per string.

The reference windows at \(j\) and \(j+s\) read the text at \(j+B\)
and \(j+s+B\), which differ by at most \(|B|/4\) replacements.
Every bit of an unmarked symbol has support greater than \(3/4\) at
its own endpoint and greater than \(1/2\) at the other. Hence it is
the majority bit at both.
\end{proof}

\begin{lemma}[Sparse convolution reduction]\label{lem:exceptions}
Given \(h\) and \(J\subseteq\{0,\ldots,N\}\) with \(S[i]\le h\)
for all \(i\in J\), one can compute in deterministic \(\softO(N)\) time
two sets of marked positions \(A\) in \(P\) and \(B'\) in \(T\),
each of size \(O(h\log^2 N)\), and offsets \(a_i\) such that
\begin{equation}\label{eq:identity}
 S[i]=a_i-\bigl|\{j\in A:j+i\in B',\ P[j]=T[j+i]\}\bigr|
 \qquad(i\in J).
\end{equation}
\end{lemma}
\begin{proof}
In each group apply Lemma~\ref{lem:marking} to the first
\(\lfloor N/2\rfloor\) positions of \(P\). Reverse \(P\) and \(X\)
and apply it to the other \(\lceil N/2\rceil\) positions. The reverse
of \(X[s:s+N]\) begins at \(r-s\) in the reversed text.
Map the marks back to their original coordinates. Their unions
\(A,B'\) have the claimed sizes since there are \(O(\log N)\) groups.
Any position left unmarked still satisfies Lemma~\ref{lem:marking}.

For each group and half, count the following aligned pairs using the
global marks and the local reference words.
\begin{itemize}
\item both endpoints are marked,
\item only the pattern endpoint is marked and differs from its reference,
\item only the text endpoint is marked and differs from its reference.
\end{itemize}
One binary correlation per case gives the counts at every shift.
Their sum over both halves is \(a_i\). Two unmarked endpoints agree.
With one mark the unmarked symbol equals the reference at the marked
endpoint. The last two counts therefore give these mismatches.
The first count includes every doubly marked pair once, since the halves
partition \(P\). Subtracting its equal-symbol pairs gives the formula.
\end{proof}

\begin{proof}[Proof of Theorem~\ref{thm:all-shifts}]
Karloff's deterministic constant-factor approximation gives
\(S[i]\le F[i]\le 2S[i]\) in \(\softO(N)\) time
\cite[p.~53]{karloff-1993-approximately-counting-mismatches}.
Output zero where \(F[i]=0\). Group the remaining shifts by the
power of two \(h\) satisfying \(h/2<F[i]\le h\), so \(h/4<S[i]\le h\).

Apply Lemma~\ref{lem:exceptions} to each group. Give its marked
positions unit weight and their symbols as colors. Reversing each
pattern index \(j\) to \(N-1-j\) puts the equal-pair count at
coefficient \(N-1+i\). Use Theorem~\ref{thm:add} with
\(\delta=\eps h/8\). For the real part \(\widehat c_i\) of the estimate,
output \(a_i-\widehat c_i+\delta\). Its excess over \(S[i]\) is between
zero and \(2\delta\le\eps S[i]\). Both lists have \(O(h\log^2 N)\)
entries, so the \(O(\log N)\) calls take
\(\softO(N+\eps^{-2})\) expected time. Choosing failure probability
at most \(N^{-20}\) per call gives the joint guarantee.
\end{proof}

\section{Estimating a sparse colored convolution}\label{sec:colored}
We first predict all coefficients in total squared error. A random
modulus lets us correct the prediction at any one output using one
cyclic coefficient on a shorter interval.

Each input lists its nonzero entries \((c,i,A_c(i))\) or
\((c,i,B_c(i))\), with \(0\le i<n\), color \(c\), and complex weight of
modulus at most one, given to inverse-polynomial working precision
in \(O(\log N)\) bits per component. Each (color, position)
pair occurs at most once per side. Different colors may share a position.
Let \(s_A,s_B\le n\) be the numbers of entries in the two lists.
The target is the ordinary convolution
\(f=\sum_c A_c*B_c\) on \([0,2n-1)\). By commutativity we may order
the lists so that \(s_A\le s_B\).

\begin{theorem}[Weighted additive convolution]\label{thm:add}
For \(n=O(N)\) and \(N^{-C}\le\delta\le N^C\), one can estimate every
\(f(z)\) to complex absolute error \(\delta\), jointly with probability
at least \(1-N^{-D}\) for any fixed \(D>0\), in expected time
\(\softO(n+s_A s_B/\delta^2)\).
\end{theorem}
\begin{lemma}\label{lem:fourier}
For nonempty lists and any integer \(1\le\gamma\le\sqrt{n/s_B}\), one can sample
in expected time \(\softO(n)\) a vector \(Y\) with \(\E Y=f\) and
\[
 \max_z\E|Y(z)-f(z)|^2=\softO(s_A/\gamma),\qquad
 \E\|Y-f\|_2^2=\softO(\gamma s_A s_B).
\]
These are exact-arithmetic moments. On a word RAM the vector can be
computed to any fixed inverse-polynomial additive precision.
\end{lemma}

We prove the lemma in Section~\ref{sec:fourier}.
\begin{proof}[Proof of Theorem~\ref{thm:add}]
A recursive call represents \(f=\lambda\sum_c A_c*B_c\), initially
with \(\lambda=1\). Empty inputs give zero. In each call let \(s_A\le s_B\)
be its list sizes, exchanging the inputs as needed.
For root length \(n_0\), put \(L=2+\lceil\log_2(2n_0)\rceil\)
and reserve error \(\eta=\delta/(100L)\) per estimate at each level.

For lists of sizes \(x,y>0\), use
Lemma~\ref{lem:fourier} with \(\gamma=\lfloor\sqrt{n/\max(x,y)}\rfloor\).
Scale the samples by \(\lambda\) and take medians of means. The pointwise
variance bound gives simultaneous error \(\theta\) with failure probability
\(N^{-20}\) in expected time
\begin{equation}\label{eq:pointwise-cost}
 \softO\!\left(n+\frac{\lambda^2 xy}{\theta^2}
                         \sqrt{\frac{n}{\max(x,y)}}\right).
\end{equation}
If \(n\le8L s_B\), use this estimate with \(\theta=\eta\).

\paragraph{Predicting a coefficient.}
Otherwise set \(m=\lceil n/(8L)\rceil>s_B\). With \(\gamma=1\), average
\(\softO(1+\lambda^2 s_A s_B/(m\eta^2))\) scaled samples to obtain
\(g\) with \(\E\|f-g\|_2^2\le m\eta^2/(C_0\log^2 N)\)
for a sufficiently large \(C_0\), using the total variance bound.
Choose a uniform prime \(p\in[m,2m]\) by sieving, independently of \(g\).
Use the fold of Fischer, Kirkpatrick and Nakos
\cite[Alg.~1, proof of Lem.~4.4 and Sec.~4.1.2]{fischer-kirkpatrick-nakos-2026-sumset-estimation},
\[
 (Fv)(r)=\sum_{y\equiv r\bmod p}\chi(y)v(y),\qquad
 \chi(y)=e^{2\pi i ty/Q},
\]
where \(Q\) is the first power of two above \(2n\) and \(t\) is
uniform modulo \(Q\), independent of \(p,g\).
For fixed \(v,z\), character orthogonality gives
\[
 \E\big|\overline{\chi(z)}(Fv)(z\bmod p)-v(z)\big|^2
 =\sum_{y\ne z}|v(y)|^2\Pr[p\mid y-z]
 \le O(\log N/m)\,\|v\|_2^2.
\]
Indeed \(y-z\) has \(O(\log N/\log m)\) prime divisors in
\([m,2m]\), which contains \(\Omega(m/\log m)\) primes.
Apply this to \(v=f-g\). The estimate
\(g(z)+\overline{\chi(z)}(Ff-Fg)(z\bmod p)\) has mean-square error
at most \(\eta^2/(100L)\). We compute \(Fg\) directly.

\paragraph{Computing the folded sum.}
A record is bad if another record on its side has the same color and
residue. Sorting identifies them. On a side of size \(x\), the expected
number of bad records is \(\softO(x^2/m)\) by the collision bound.
The pairs touching them contribute
\(\lambda\sum_c A_{c,\rm bad}*B_c\) and
\(\lambda\sum_c A_{c,\rm good}*B_{c,\rm bad}\).
Use \eqref{eq:pointwise-cost} on each term to precision \(\eta/(2\lceil 2n/p\rceil)\) so their
folded sum has error at most \(\eta\) at every residue, since each
residue receives at most \(\lceil 2n/p\rceil\) coefficients.

Multiply the good entries by \(\chi\) and fold their positions.
Their scaled cyclic convolution gives the good part of \(Ff\) since
\(\chi(x)\chi(y)=\chi(x+y)\), and each (color, residue) occurs
at most once per side. Tile the first folded input in \(L\) periods of
length \(p\) and the second in \(L-1\). At output \(z=(L-1)p+r\),
\(0\le r<p\), every right index \(j\) has \(0\le z-j<Lp\).
As \(j\) runs through its \(L-1\) periods, the ordinary convolution
counts the entire cyclic coefficient \(L-1\) times.
One recursive call with
\[
 n'=Lp\le n/2,\qquad \lambda'=\lambda/(L-1)
\]
therefore gives the remaining part at one coefficient per residue.
Each tiled list has at most \(n'\) entries since \(s_B<p\).
Add the folded bad-pair estimates to obtain \(Ff\) for decoding.

\paragraph{Cost and accuracy.}
Let \(x,y\) be the two list sizes in either order. If \(X\) records
on the first side are bad, their correction uses \(X\) entries on that
side and at most \(y\) on the other. The size-dependent factor in
\eqref{eq:pointwise-cost} is at most \(y\sqrt{nX}\), since the larger
input to the correction has size at least \(X\). Its expectation is at most
\(y\sqrt{n\E X}=\softO(xy\sqrt{n/m})\) by Jensen's inequality.
For either correction \(xy=s_A s_B\) and \(n/m=O(L)\). Thus the predictor
and both corrections together cost \(\softO(n+\lambda^2 s_A s_B/\delta^2)\)
in expectation. The terminal estimate has the same bound since \(n/s_B\le8L\).

Tiling multiplies the list sizes by at most \(L\) and \(L-1\), and divides
\(\lambda\) by \(L-1\). Thus \(\lambda^2 s_A s_B\) grows by a factor of
at most \(L/(L-1)\) per descent. Each descent halves \(n\), so there
are at most \(L-1\) descents and the cumulative factor is at most \(e\).
Summing the level costs gives the claimed bound.

For a fixed root output the child index is determined before the
child's random choices. Markov's inequality bounds the probability
of a prediction error above \(\eta\) by \(1/(100L)\) at each level.
A union bound along this path, including the pointwise estimates,
gives probability above \(0.9\) that every local error is at most \(2\eta\).
These errors sum to at most \(2L\eta\), since the decoder multiplies the child error
by a unit phase. Repeat the whole algorithm independently \(O(\log N)\)
times. Coordinatewise medians of the real and imaginary parts succeed
at every output with probability at least \(1-N^{-D}\) by Chernoff
and a union bound.

At depth \(j\) the denominator of \(\lambda=(L-1)^{-j}\) has
\(O(L\log L)\) bits and can be handled exactly in polylogarithmic time.
Round all modulated entries within the
unit disk. Each incidence has at most one partner per sum, so
entrywise error \(\xi\) contributes \(O(N\xi)\) per coefficient.
Inverse-polynomial precision absorbs roundoff within the remaining
tolerance.
\end{proof}

\section{A Fourier estimator for colored convolution}\label{sec:fourier}

We prove Lemma~\ref{lem:fourier} on a prime cycle \(\mathbb F_U\) of size
\(2n<U=O(n)\), so ordinary sums do not wrap. Empty inputs give zero.
Random phases combine the colors in one convolution. At frequencies
where the first input has high energy, we reduce the variance by splitting
each input into buckets and convolving only corresponding buckets.

Write \(S_A(\ell)=\sum_c|\widehat A_c(\ell)|^2\) and define \(S_B\)
likewise. Our Fourier transform is unnormalized, so
\(\sum_\ell S_A(\ell)\le Us_A\). For now fix a frequency set \(J\)
and a bucket count \(1\le q\le U\) with
\begin{equation}
 (q-1)|J|\le U/\gamma,\qquad S_A(\ell)=O(\gamma q s_A)\quad(\ell\in J).
 \label{eq:frequency-group}
\end{equation}
The first bound gives \(q|J|\le2U\), the cost of the frequency products.
The second bounds the energy per bucket. Let \(P_J\) retain the frequencies in \(J\). Its convolution kernel
\(K=P_J\ind_{\{0\}}\) has \(\|K\|_2^2=|J|/U\).

Split \([0,U)\) into \(q\) consecutive intervals of nearly equal sizes
\(\lfloor U/q\rfloor,\lceil U/q\rceil\). Write \(p_u\) for the fraction
of the cycle in interval \(u\). On each side independently, label position
\(x\) by the interval containing \(ax+b\bmod U\), for uniform independent
\(a,b\in\mathbb F_U\). The labels of two distinct positions are independent
because their affine images determine \(a,b\).

Translate each \(A_c,B_c\) by opposite uniform offsets \(T_c,-T_c\),
independently by color. Each equal-color pair keeps its sum while its
endpoints move uniformly around the cycle. Let \(A_{uc},B_{uc}\) be the translates
restricted to positions labeled \(u\) on their respective sides.
With independent uniform fourth roots of unity \(\sigma_{uc}\), return
\[
 Z=\sum_u\frac1{p_u}P_J\!\left[
       \left(\sum_c\sigma_{uc}A_{uc}\right)*
       \left(\sum_c\overline{\sigma_{uc}}B_{uc}\right)\right].
\]
Write \(Z_{=}\) and \(Z_{\ne}\) for the terms with equal and distinct colors.

\begin{lemma}[Equal colors]\label{lem:fourier-equal}
\(Z_{=}\) has mean \(P_J f\) and variance \(O(s_A/\gamma)\) at each output and \(O(s_A s_B/\gamma)\) in total.
\end{lemma}
\begin{proof}
A pair \((i,j)\) gets weight \(1/p_u\) if both labels are \(u\), and zero
otherwise. Its mean is one even conditional on either label, and its
second moment is \(\sum_u p_u^2/p_u^2=q\). Distinct pairs have
uncorrelated weights. If they share an endpoint, condition on its label
and use independence at the other endpoints. If both endpoints differ,
the four labels are independent. The conditional mean given all
translations is \(P_J f\), since each equal-color sum is preserved.

Let \(g(y)\) count the equal-color pairs of nonzero entries with sum \(y\).
Each entry of \(A\) has at most one partner of its color at sum \(y\),
so \(g(y)\le s_A\). Summing over \(y\) counts at most \(s_A s_B\) pairs.
Fix \(i\). After translation the number of these pairs at \((i,y-i)\)
is a sum of independent indicators, one per color, of total mean
\(\mu=g(y)/U\le1\). Its second moment is at most \(\mu+\mu^2\le2\mu\).
This bounds the expected squared magnitude of their combined contribution,
since each has modulus at most one. Conditional on the translations, the
variance of the projected sum adds over position pairs, each weighted with
variance \(q-1\). Averaging and summing over \(i\) gives
\[
 \operatorname{Var} Z_{=}(z)\le 2(q-1)\sum_y |K(z-y)|^2g(y).
\]
Take the maximum or the sum over \(z\) and use
\((q-1)\|K\|_2^2=(q-1)|J|/U\le1/\gamma\).
\end{proof}

\begin{lemma}[Distinct colors]\label{lem:fourier-distinct}
\(Z_{\ne}\) has mean zero conditional on the buckets and translations, and
\(\E|Z_{\ne}(z)|^2=\E\|Z_{\ne}\|_2^2/U=O(\gamma s_A s_B/U)\) for every \(z\).
\end{lemma}
\begin{proof}
For \(c\ne e\), the products \(\sigma_{uc}\overline{\sigma_{ue}}\)
are centered and orthogonal across distinct triples \((u,c,e)\), since
\(\E\sigma=\E\sigma^2=0\). Thus their variances add.
For each triple the two masked arrays are independent and their laws
are invariant under translation.
Their projected convolution has the same second moment at every output.

At frequency \(\ell\), pairwise independence of the bucket labels gives
\begin{equation}
 \E|\widehat A_{uc}(\ell)|^2
 =p_u^2|\widehat A_c(\ell)|^2+p_u(1-p_u)\|A_c\|_2^2 .
 \label{eq:affine-mask}
\end{equation}
Indeed the diagonal terms in the squared Fourier sum survive with
probability \(p_u\), and all others with probability \(p_u^2\).
Summing over \(c\) gives \(O(\gamma p_u s_A)\) on \(J\), by
\eqref{eq:frequency-group} and \(p_u\le2/q\). The same formula on the right
gives at most \(p_u^2S_B(\ell)+p_u s_B\). By independence and Parseval,
\[
 \E\|Z_{\ne}\|_2^2
 \le \frac1U\sum_{\ell\in J}\sum_u
 O(\gamma s_A)\bigl(p_u S_B(\ell)+s_B\bigr)
 = O(\gamma s_A s_B).
\]
The last bound uses \(\sum_u p_u=1\), \(\sum_\ell S_B(\ell)\le U s_B\),
and \(q|J|\le 2U\).
\end{proof}

\begin{proof}[Proof of Lemma~\ref{lem:fourier}]
Estimate \(S_A(\ell)+s_A\) within a factor of two at every frequency.
The squared Fourier magnitude of a random signed sum of the \(A_c\)
has mean \(S_A(\ell)\) and second moment at most \(3S_A(\ell)^2\).
Add \(s_A\) to the median of constant-size averages. With \(O(\log N)\)
FFTs the failure probability is at most \(N^{-C_1}\) for any fixed \(C_1\).
Sort frequencies
by decreasing estimate. Group ranks \(r\) through \(\min(2r-1,U)\) for
each power of two \(r\le U\), with \(q=\lceil U/(\gamma r)\rceil\).
Then \((q-1)|J|\le U/\gamma\). On success the estimates sum to \(O(Us_A)\),
giving \(S_A(\ell)=O(Us_A/r)=O(\gamma q s_A)\) on each group.

For every group satisfying \eqref{eq:frequency-group}, the two lemmas give
\begin{equation}\label{eq:batch}
 \E|Z(z)-P_J f(z)|^2=O(s_A/\gamma),\qquad \E\|Z-P_J f\|_2^2=O(\gamma s_A s_B),
\end{equation}
since \(\gamma^2 s_B\le n<U\) and \(Z_{\ne}\) is centered conditional on \(Z_{=}\).
Sum fresh independent samples over the \(O(\log N)\) groups. Their means
sum to \(f\) for every partition. On success their variances add.
Even on failure each coefficient is polynomially bounded, since
\(1/p_u\le U\), \(|K(z)|\le1\), and there are at most \(n^2\) pairs.
Taking \(C_1\) large gives the unconditional bounds.

Each bucket is an arithmetic progression, possibly empty or the full
cycle when the slope is zero. On a progression \(b'+a'j\), \(0\le j<d\),
a Fourier value at \(\ell\) is \(\sum_{j<d}v_j e^{-2\pi i jx}\) at
\(x=a'\ell/U\), times the phase \(e^{-2\pi i b'\ell/U}\). The local Taylor FFT takes
\(\softO(d+|J|)\) time \cite[Sec.~3.1]{anderson-dahleh-1996-rapid-dft}.
On a power-of-two grid of size \(8d\le D<16d\), FFTs of \((j/d)^kv_j\)
give the Taylor coefficients about the nearest grid point \(x_0\), scaled
so their multipliers are \((-2\pi i d(x-x_0))^k/k!\).
Since \(2\pi d|x-x_0|<1/2\), the tail after \(t\) terms is at most
\(2^{1-t}\sum_j|v_j|\). Thus \(O(\log N)\) terms suffice with logarithmic
word precision.

The buckets partition each side, so their lengths sum to \(U\) and
each incidence is read once. Generate phases for the colors encountered
in each bucket and sum the frequency products. Each group costs
\(\softO(U+q|J|)=\softO(n)\). One inverse FFT gives the output.
Prime-length transforms reduce to padded convolutions by the chirp identity.
The bucket weights and frequency products have polynomial magnitude,
so logarithmically many guard bits suffice for the final sum.
\end{proof}

\section*{AI disclosure}

I obtained the results of this paper in cooperation with OpenAI Codex
(GPT-6). The model also assisted in preparing the manuscript. I take
full responsibility for its contents.

\end{document}